# CAD-Integrated Expert System for Manufacturability Assessment of Sheet Metal Parts

Aung Nyein Soe*, Hans Vanhove, Joost R. Duflou

*Department of Mechanical Engineering, KU Leuven, Celestijnenlaan 300, 3001 Heverlee, Belgium, Member of Flanders Make*

* Corresponding author. Tel.: +32 492692534. *E-mail address:* aung.nyeinsoe@kuleuven.be

**Abstract**

In sheet metal fabrication smaller series are commonly produced from flat blanks that are bent into 3D components. Accessing whether a computer aided design (CAD) model is both geometrically manufacturable by laser cutting and press brake bending at the design stage is essential for detecting and correcting problematic features before production. This paper presents a CAD-integrated expert system that automates manufacturability assessment of sheet metal parts directly from STEP files. The system operates on the exact boundary representation geometry using the OpenCASCADE topology kernel and a dedicated feature recognition engine. It integrates three key analyses: (i) unfoldability evaluation producing a geometrically accurate flat pattern, (ii) material efficiency assessment using geometric descriptors, and (iii) rule-based design for manufacturing checks on the original 3D geometry. The proposed framework provides designers with integrated feedback on producibility and expected material utilization efficiency, enabling informed design improvements early in the development process.

## 1. Introduction

Sheet metal fabrication remains one of the most widely used manufacturing routes for producing structural and functional components, especially in applications where low weight, high stiffness, and economical mass production are required. In industrial practice, sheet metal parts are typically manufactured through a sequence of cutting and forming operations, with laser cutting and air bend bending being two of the most common processes. Because many design decisions made at the CAD stage strongly influence downstream manufacturing cost, quality, and lead time, manufacturability should be assessed as early as possible rather than as part of process planning. Earlier consideration of manufacturability reduces costly redesign loops and supports concurrent engineering between design and manufacturing [1,2].

The literature on automated manufacturability evaluation for sheet metal components shows that the problem extends beyond a simple feasible/infeasible decision. Rama and Rao categorize automated manufacturability evaluation into three phases: verification, quantification, and optimization, and further distinguish manufacturability verification approaches as rule based, plan based, or hybrid [3]. In rule-based systems, design attributes are inspected directly against manufacturing constraints, whereas plan-based systems attempt to generate a manufacturing plan before assessing feasibility. Earlier expert systems and CAD oriented advisory tools demonstrated the practical value of embedding manufacturing knowledge into design environments so that violations could be identified before production [4–7]. However, these studies also show that manufacturability knowledge is often distributed across separate systems and process specific analyses.

A key prerequisite for automated sheet metal manufacturability analysis is feature recognition [8]. Raw CAD models provide low level geometric and topological entities, but manufacturability reasoning requires higher level manufacturing semantics such as bends, holes, slots, and other cut features [9]. Recent rule reasoning work for sheet metal emphasizes that manufacturability analysis depends on the construction of topological face sets and standardized feature information models prior to rule evaluation [10]. The same study also highlights that manual extraction of geometric information is inefficient and error prone, especially for parts containing complex features. More generally, recent automatic feature recognition (AFR) literature classifies feature recognition methods into rule-based and learning-based categories and notes that rule-based approaches, although interpretable, can become inefficient, inflexible, and difficult to extend when features intersect or vary significantly [11,12].

In parallel, learning-based feature recognition is receiving increasing attention in CAD/CAPP integration. Recent deep learning studies on sheet metal AFR points out that many existing methods rely on voxel or point cloud conversion, which lose valuable B-rep geometry and topology information that are important for manufacturing interpretation [9,13]. To overcome this, graph representations of B-rep models and graph neural networks have been proposed for recognizing sheet metal features directly from topological and geometrical relationships. These developments indicate that reasoning based on B-rep remains highly relevant for manufacturability analysis, both for current rule-based systems and for future data driven extensions [10,14,15].

Material utilization introduces a further dimension of manufacturability, especially for laser cut parts. Nesting is widely used to reduce scrap by arranging multiple parts on a sheet as efficiently as possible [16–18]. Recent work on nesting-based manufacturing highlights that scrap reduction is important not only for cost but also sustainability, and that nesting remains computationally complex [19]. The same study argues that predicting scrap or nestability at early design and planning stages is valuable because the final layout is often unknown and full nesting optimization is time consuming. This motivates the use of geometry-based proxies for early assessment of material utilization efficiency before detailed nesting is actually performed.

Despite substantial progress in rule-based checking, feature recognition, bending process planning, and nesting evaluation, these aspects are still commonly addressed in isolation. Existing rule-based sheet metal systems focus mainly on feature recognition and compliance checking, while integrated planning studies concentrate on production performance across cutting and bending [9,20–22], and recent learning-based nesting studies focus on scrap prediction rather than CAD-integrated manufacturability feedback [19]. As a result, there remains a need for a unified framework that can operate directly on a standard CAD model, interpret manufacturing features from exact B-rep geometry, assess whether the folded part can be unfolded into a valid flat pattern, estimate material utilization related behavior of the developed part, and evaluate feature level fabrication rules on the original 3D geometry.

Addressing this gap, this paper presents a CAD integrated expert system for manufacturability assessment of sheet metal parts directly from STEP files. The proposed framework operates on the exact boundary representation using the OpenCASCADE topology in combination with a dedicated feature recognition layer. It integrates three complementary analyses within a single workflow. Through this integration, the system provides early and interpretable feedback on both geometric producibility and expected material utilization efficiency, consistent with the broader objective of CAD integrated design support for sheet metal laser cutting and air bending.

**Nomenclature**

| | |
|---|---|
| $r$ | Inner radius |
| $\theta$ | Bend angle |
| $BA$ | Bend allowance |
| K | k-factor |
| T | Thickness |
| W | Width or diameter of cut features |
| L | Distance |
| A | Part area |
| P | Perimeter |
| $A_{bbox}$ | Bounding box area |
| $A_{hull}$ | Convex hull area |
| $A_{self-NFP}$ | Self no-fit polygon area |
| $P_{self-NFP}$ | Self no-fit polygon perimeter |

## 2. Methodologies

The proposed system targets an integrated manufacturability assessment directly from a standard step file representing a folded sheet metal part. The assessment consists of three interconnected components. First, the system determines whether the folded geometry can be transformed into a valid flat pattern. Second, the resulting flat pattern is analyzed to estimate its expected material efficiency during nesting. Third, the original 3D geometry is evaluated against expert design for manufacturing (DFM) rules for laser cutting and air bending, as summarized in Table 1. All three components share a common B-rep feature recognition engine, and all geometric measurement are performed using exact boundary representation computations rather than mesh-based approximations.

The input to the system is a STEP (ISO 10303-21) file containing the solid B-rep model of the sheet metal part. In this work, the STEP data conform to the AP214 application protocol, which provides full support for B-rep geometry. The model is loaded into the OpenCASCADE (OCC) topology kernel, providing access to the full hierarchy of shells, faces, edges, and vertices. On top of this kernel, an in-house sheet metal library is used as the feature recognition layer to extract relevant manufacturing semantic information without user intervention. Three recognition operations (side thickness detection, face classification, and bend recognition) are performed as prerequisites for the subsequent assessment stages. The sheet thickness is obtained from the consistent offset between opposing sheet faces and bend regions are recognized from cylindrical surfaces and are described by their inner radius, outer radius, bend angle, and associated face set.

For the unfoldability assessment, the recognized sheet metal model is converted into a flat pattern through sequence of graph-based geometric operations. Planar sheet faces are first identified and grouped where coplanar continuity exists. A face adjacency graph is then constructed in which each node represents a planar face and each edge represents a topological connection through a bend. A spanning unfolding tree is extracted from this graph using Breadth-First Search (BFS), rooted at the planar face with the largest area. The folded part is subsequently unfolded by rotating each child face about its virtual bend axis into the plane of its parent face while propagating cumulative rigid transformations along the tree.

To account for material deformation in the bend zone, the bend allowance is incorporated during the unfolding process according to Eq. 1, where $\theta$ is the bend angle, $r$ is the inner bend radius, $T$ is the sheet thickness, and $K$ is the k-factor describing the position of the neutral axis within the sheet thickness In this study, K is taken as 0.44, which corresponds to a commonly used default value of for air bending of sheet mild steel. The bend characteristics required for this calculation are obtained directly from the feature recognition layer. The unfolding transformation is explained in detail in Section 3.

Once a flat pattern has been generated, it is subjected to a descriptor-based geometric nestability assessment. The fused flat geometry is projected into a 2D representation and exported for geometric analysis. Six geometric descriptors related to potential material utilization are then computed from the flat pattern, namely rectangularity, convexity, circularity, packing score, NFP compactness, and hole ratio, as defined in Eq. 2-7. The net part area is obtained as the outer contour area minus the total hole area, while the perimeter includes both the outer boundary and the perimeters of internal holes. The self-NFP is computed from the outer contour of the flat pattern and represents the boundary of all relative positions at which two identical copies of the part come into contact without overlapping. The self-NFP area $A_{self-NFP}$ and perimeter $P_{self-NFP}$ are then obtained directly from the resulting polygonal boundary.

In parallel, the original folded 3D geometry is evaluated using a rule-based manufacturability module. Expert rules are checked directly on the OCC B-rep using exact minimum distance computations. The evaluated rules include cut width to thickness, minimum bend radius, hole to bend distance, hole to hole distance, slot to bend, and slot to edge distance. Each rule returns one of the three outcomes: Pass, Warning, or Violation. This stage provides interpretable feedback on whether the part satisfies practical fabrication constraints for laser cutting and press brake.

Table 1. Generic manufacturing rules to be evaluated.

| Rules | Condition |
| --- | --- |
| Hole to thickness | $W > T$ |
| Minimum Bend Radius | $r \geq T$ |
| Hole to Bend | $L > 2.5 * T$ |
| Hole to Hole | $L \geq W_1/2 + W_2/2 + 2 * T$ |
| Slot to Bend | $L > 4T$ |
| Slot to Edge | $L > 3T$ |

$$BA = \frac{\theta . \pi}{180} (r + K . T) \tag{1}$$

$$\text{Rectangularity} = \frac{A}{A_{bbox}} \tag{2}$$

$$Convexity = \frac{A}{A_{hull}} \tag{3}$$

$$Circularity = \frac{4\pi A}{P^2} \tag{4}$$

$$Hole\ ratio = \frac{A}{A_{hole}} \tag{5}$$

$$NFP\ compactness = \frac{4\pi\ A_{self-NFP}}{P_{self-NFP}^2} \tag{6}$$

$$Packing\ score = \frac{A}{A_{self-NFP}} \tag{7}$$

## 3. Results and Discussion

### *3.1. Side face recognition and shell decomposition*

The first result of the proposed system is the successful decomposition of the B-rep model into sheet metal specific face groups. As shown in Fig. 1, the recognition layer correctly identifies the side thickness faces of the part. Importantly, this side face set is not limited to a single surface type, meaning that, depending on the local geometry, it may contain both planar faces and cylindrical faces. This is consistent with the adopted feature recognition strategy, in which face roles are assigned semantically rather than purely by primitive geometry. In the context of sheet metal, these side faces represent the thickness defining connection between the two principal sheet surfaces and therefore must be isolated before any unfolding operation can be applied.

After removing the recognized thickness faces, the remaining model is reduced to the two principal sheet shells, namely the top and bottom shell. This result is important because it confirms that the recognition layer can recover the the two principal surfaces of the part directly from the exact B-rep without user intervention, meshing, or manual labelling. In other words, Fig. 1 validates the geometric preprocessing step on which the rest of the workflow depends. If side faces were incorrectly retained or if top and bottom surfaces were grouped ambiguously, the subsequent adjacency graph would be contaminated by non-developable geometry, leading to incorrect face connections and an unreliable flat pattern generation. The clean shell separation observed in Fig. 1 therefore provides the required basis for robust unfoldability analysis.

This decomposition also has a broader manufacturability implication. In the proposed framework, unfoldability is not treated merely as a geometric conversion problem, but as an early manufacturability criterion. A part that cannot be reduced to a valid pair of principal shells is unlikely to represent a consistent bendable sheet metal component. Therefore, the result shown in Fig. 1 is already a first level feasibility check and demonstrates that the example part conforms to the expected topological structure of a folded sheet metal part with identifiable sheet sides, bends and cut boundaries.

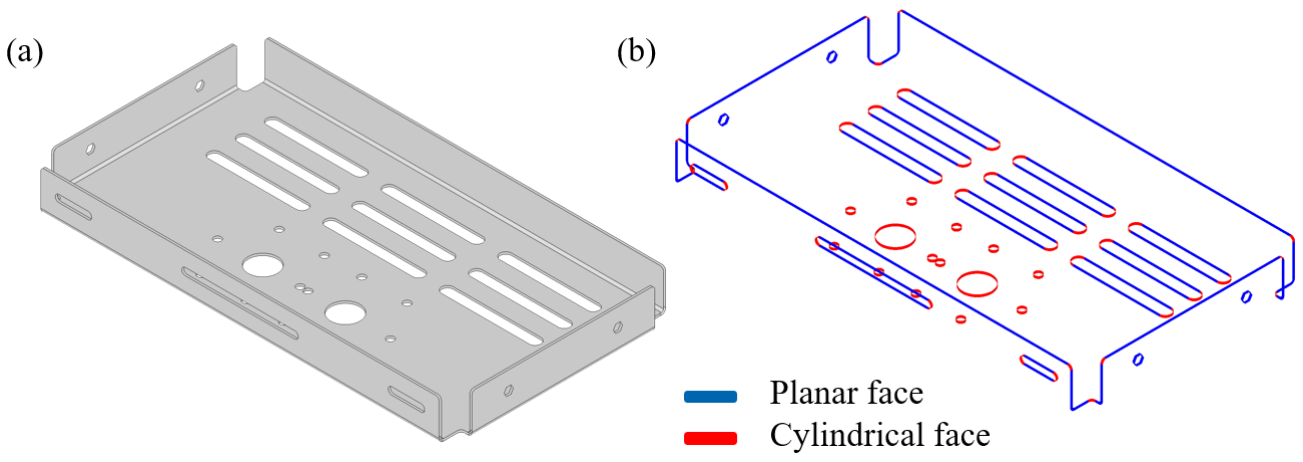

Fig. 1. (a) Compound with no thickness faces; (b) Thickness faces.

### *3.2. Unfolding transformation*

Once the side faces have been removed and the sheet shells isolated, the part is processed by the unfolding module. Fig. 2 illustrates the corresponding unfolding transformation. For each edge in the spanning tree, the child planar region is first rotated about the virtual bend axis, then translated into the plane of the parent face, and finally offset according to the computed bend allowance. These operations correspond to the transformation $G = R.T.T'$ shown in Fig. 2. The resulting gaps between adjacent panels are then filled with flat bend faces flat bend zones to form a continuous flat pattern. The results shown in Fig. 2 confirm that the recognised B-rep entities are sufficient not only for topology extraction but also for the geometric development of the folded part into a manufacturing relevant flat representation.

From the perspective of manufacturability assessment, Fig. 2 demonstrates that the example part satisfies the structural assumptions required by the unfolding algorithm. The component contains a connected set of developable panels linked through recognised bend regions, and these panels can be transformed into a common plane without ambiguity in the parent-child sequencing. In practical terms, this indicates that the part can be unfolded without resulting in geometric inconsistencies such as face overlap or self-interference, which would otherwise prevent the creation of an accurate flat pattern. Because the flat pattern is valid, the part passes the unfoldability stage and can proceed to the material utilization analysis. Consequently, successful unfolding represents a meaningful manufacturability outcome rather than merely an intermediate computational step.

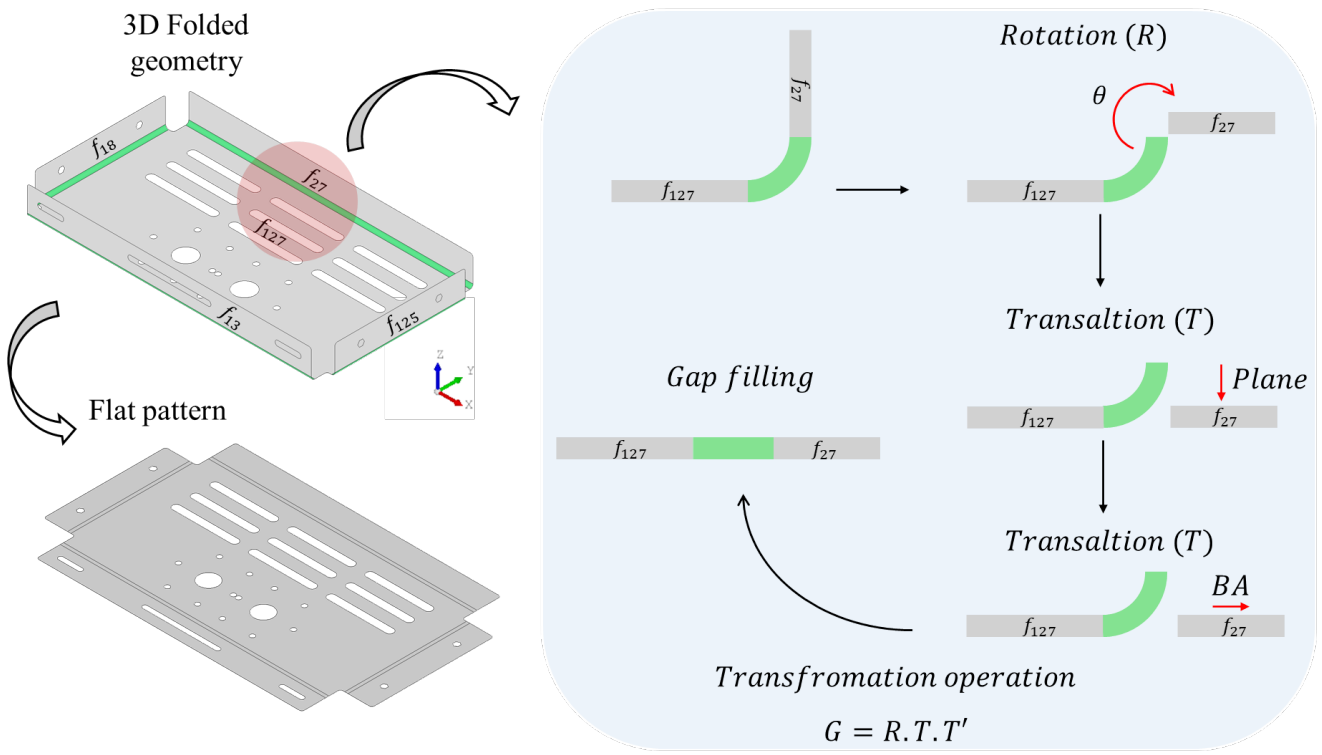

Fig. 2. Unfolding transformation based on the spanning tree via BFS. Note that the illustrated face pair represents two planar faces linked by a bend face. It is a schematic view for explaining the transformation sequence and should not be interpreted as a side face of the sheet metal geometry.

### *3.3. Nestability analysis of unfolded part*

After a valid flat pattern generation without self-intersection, the proposed system performs a geometric nestability assessment of the unfolded part. This stage does not implement a full industrial nesting optimization. Instead, it derives a compact set of geometric descriptors from the 2D outline of the unfolded part and from its corresponding self-NFP. These descriptors are intended as rapid proxy indicators for early-stage design assessment, allowing the geometry to be evaluated in terms of whether it is likely to exhibit relatively more favorable or less favorable material utilization behavior during nesting.

The individual results for the example part are summarized in Table 2. The table shows a part area of 231586.85 $mm^2$ and a total hole area of 25496.87 $mm^2$. In addition, the normalized shape descriptors include rectangularity = 0.943, convexity = 0.833, circularity = 0.078, and packing score = 0.22. These values provide a useful geometric profile of the flattened part. The high rectangularity indicates that the part occupies its bounding box efficiently, meaning that its overall external envelope is fairly compact and does not waste large bounding box regions. The convexity value, although still relatively high, is lower than the rectangularity, showing that the contour contains concavities or cut driven deviations from a purely convex outline. The very low circularity is expected for a tray like sheet metal component composed of elongated straight segments, cut outs, and flanges rather than a rounded compact shape.

Among these descriptors, the packing score is the most directly relevant nestability indicator in the proposed formulation because it relates the net part area to the area of the self-NFP. The reported value of 0.22 indicates that the self-NFP area is substantially larger than the net part area. This suggests that, although the part is compact in its overall footprint, it does not possess especially strong self-interlocking characteristics when identical copies are translated relative to one another. In practical terms, the design is likely to behave more like a regular footprint with limited mutual engagement rather than a strongly interlocking contour.

More broadly, Table 2 demonstrates the benefit of linking the unfolding module to the nestability module in a single workflow. The same flat pattern that confirms geometric developability can immediately be analysed for material efficiency implications. This enables the designer to move beyond the question of whether a part can be manufactured and toward the question of whether it can be manufactured efficiently with respect to raw material usage. Such integration is particularly relevant in sheet metal design, where a geometry may be fully bendable and rule complaint while still being economically suboptimal because of poor nesting behaviour.

Table 2. Individual nestability analysis.

| Remarks | Condition |
| --- | --- |
| Part area ($mm^2$) | 231586.85 |
| Total hole area ($mm^2$) | 25496.88 |
| Hole ratio | 0.09 |
| Number of holes | 30 |
| Part perimeter ($mm$) | 6096.77 |
| BBox area ($mm^2$) | 277781.17 |
| NFP area ($mm^2$) | 1048837.08 |
| NFP perimeter ($mm$) | 4301.36 |
| NFP compactness | 0.943 |
| Rectangularity | 0.833 |
| Circularity | 0.078 |
| Convexity | 0.87 |
| Packing score | 0.22 |

### *3.4. Feature-level manufacturability evaluation*

The final stage is the rule-based manufacturability assessment of the original folded 3D geometry, shown in Fig. 3. In contrast to the unfolding and nestability stages, which operate on the developed flat pattern, this stage is performed directly on the exact OCC B-rep of the as designed part. All rule checks therefore preserve the full geometric and topological meaning of the original CAD model and are evaluated using exact B-rep distance computations rather than projected or mesh-based approximations. As output each applicable feature is labeled as Pass, Warning or Violation, providing an interpretable indication of whether the design satisfies practical fabrication constraints for laser cutting and bending.

Fig. 3a shows the classified manufacturing features used as inputs into the rule engine. The recognition layer successfully separates the relevant entities into bends, slots, circular holes, and hexagon holes, allowing each rule to be applied only to the appropriate subset of the geometry. This step is essential because the implemented checks are specific to features. Bend related checks require access to bend face groups and their inner radii, cut proximity rules require correctly identified hole and cut feature face sets, and slot related checks require additional geometric validation to distinguish true elongated slots from other visually similar openings.

Fig. 3b and Table 3 present the results of manufacturability rule evaluation in two complementary forms. Table 3 provides the quantitative summary, reporting the number of features classified as Pass, Warning, and Violation for each rule. Fig. 3b provides the spatial visualization of those same three levels on the 3D geometry by overlaying the aggregated rule status directly on the original folded part. In this visualization, green denotes Pass, orange denotes Warning, and red denotes Violation, while the base geometry remains neutral. In effect, Table 3 answers the question of how many features fall into each category, whereas Fig. 3b answers the question of where those features are located on the actual part. This correspondence makes the evaluation more interpretable than a standalone summary table or a standalone color plot.

The quantitative results in Table 3 show that the example part is largely manufacturable, although not completely free of marginal or problematic regions. For the cut width to thickness (Rule 1), all 30 evaluated features are classified as Pass, confirming that the recognized cuts are sufficiently wide related to the sheet thickness. For the minimum bend radius (Rule 2), all four bends are classified as Warning, with no Pass and no Violation. This implies that the bend radii remain within the acceptable range, but marginal, with a limited design margin. For the cut to bend (Rule 3), all 14 evaluated features are classified as Pass, demonstrating that the relevant cuts maintain adequate clearance from their associated bend regions. Similarly, the slot to bend and slot edge (Rule 5 and 6) checks both return 12 Pass cases and no Warning or Violation, which indicates that the slot placement is satisfactory with respect to both bend deformation risk and edge integrity.

The most critical outcome appears in the cut to cut (Rule 4) evaluation, where 28 features are classified as Pass and 2 as Violation. This indicates that the two local regions in the part do not provide sufficient material ligament between neighboring cut features. From a manufacturing perspective, this is important because too little material between adjacent cuts can weaken the sheet locally, reduce dimensional robustness, and increase the risk of tearing or deformation during cutting or subsequent forming. In Fig. 3b violated regions appear in red, while the bends flagged as Warning in Rule 2 are shown in orange. This direct visual correspondence between the rule counts and the 3D model is one of the main strengths of the proposed approach.

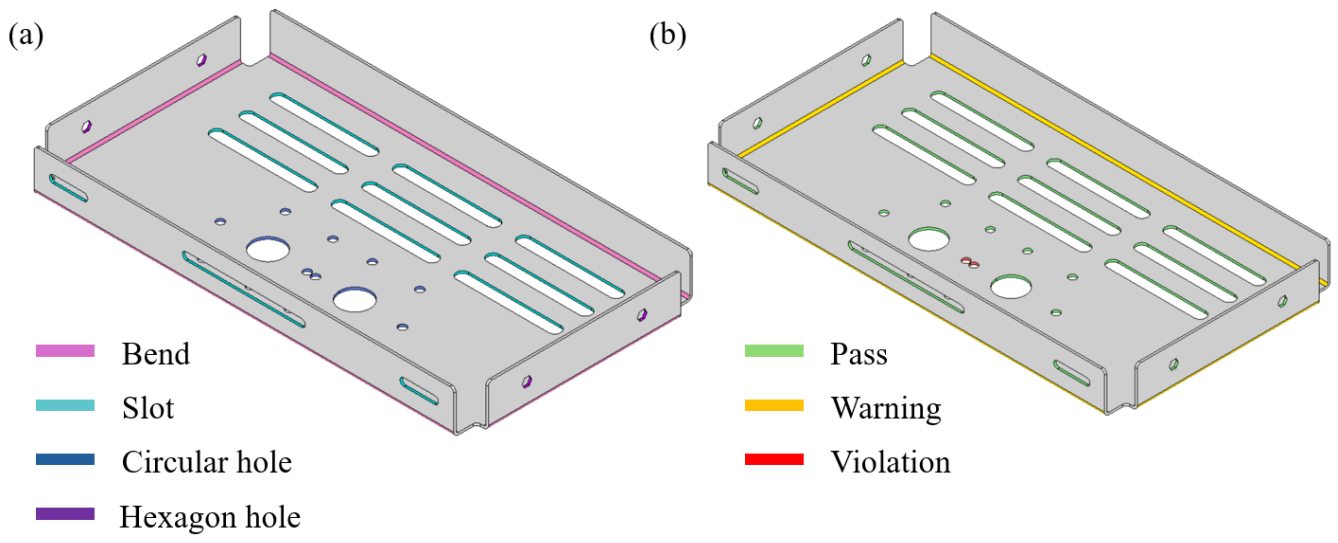

Fig. 3. (a) Feature classification and (b) Manufacturability evaluation.

Table 3. Manufacturing rule summary.

| Rule | Pass | Warn | Fail |
| --- | --- | --- | --- |
| Rule 1: Cut width to Thickness | 30 | 0 | 0 |
| Rule 2: Min Bend radius | 0 | 4 | 0 |
| Rule 3: Cut to Bend | 14 | 0 | 0 |
| Rule 4: Cut to Cut | 28 | 0 | 2 |
| Rule 5: Slots to Bend | 12 | 0 | 0 |
| Rule 6: Slots to Edge | 12 | 0 | 0 |

## 4. Future work

Future work will focus on advancing the current rule-based and geometry-driven framework toward a more intelligent and automated manufacturability support system. First, the feature recognition module will be extended using deep learning techniques to improve scalability, robustness, and adaptability to more complex sheet metal geometries and a wide range of feature variations. Second, further research will explore the development of an intelligent agent capable of automatically evaluating the recognized manufacturing features against the corresponding rules. When a violation is detected, the model will not only identify the problematic region but will also suggest or perform suitable geometric modifications to improve the design. In this way, the current framework can evolve from a manufacturability assessment tool into a manufacturability-aware design editing system that actively supports design improvement.

## 5. Conclusions

The presented results demonstrate that exact B-rep based manufacturability assessment can be integrated into a single CAD-oriented workflow for sheet metal parts. The framework was able to generate a valid flat pattern, provide geometry-based indicators of potential nesting behavior, and evaluate manufacturing rules directly on the original folded model. By combining quantitative summaries with direct localization of pass, warning, and violation regions on the 3D geometry, the method provides interpretable feedback for early design improvement. The approach therefore shows clear potential as a design support tool for sheet metal components manufactured by laser cutting and air bending.